\documentclass[12pt,journal,onecolumn,draftclsnofoot]{IEEEtran}
\usepackage[T1]{fontenc}
\usepackage{lmodern}
\usepackage{amsmath,amssymb,amsthm,booktabs}
\usepackage{graphicx,microtype,xcolor,tikz}
\usepackage[hidelinks]{hyperref}
\hypersetup{pdftitle={Causal Quantization of Ordered Vectors: Finite Horizons and High-Resolution Limits},pdfauthor={Yiqian Liang}}
\newtheorem{theorem}{Theorem}[section]
\newtheorem{lemma}[theorem]{Lemma}
\newtheorem{proposition}[theorem]{Proposition}
\newtheorem{corollary}[theorem]{Corollary}
\theoremstyle{definition}
\newtheorem{definition}[theorem]{Definition}

\theoremstyle{remark}
\newtheorem{remark}[theorem]{Remark}
\newcommand{\Sd}{\mathcal S_d}
\newcommand{\Bstar}{B^\star}
\newcommand{\norminf}[1]{\lVert #1\rVert_\infty}
\newcommand{\ceil}[1]{\left\lceil #1\right\rceil}
\newcommand{\floor}[1]{\left\lfloor #1\right\rfloor}

\DeclareMathOperator{\vol}{vol}

\newcommand{\BT}{B_T^\star}

\title{Causal Quantization of Ordered Vectors:\\
Finite Horizons and High-Resolution Limits}
\author{Yiqian Liang\thanks{Yiqian Liang is with the University of Cambridge,
United Kingdom (e-mail: yl992@cam.ac.uk).}}
\begin{document}
\maketitle
\begin{abstract}
A causal quantizer must meet a global error bound on every input.
A finer bound applies when the input is close to the preceding reconstruction.
How many transmissions determine the alphabet size needed for indefinite operation?
We answer this question for ordered vectors under maximum coordinate error.
For fixed real tolerances, the exact minimum stabilizes after finitely many
transmissions. Even in one dimension the first increase from one symbol
to two can be delayed arbitrarily. At high resolution, the leading term
in dimension \(d\) is determined by at most \(2d+1\) transmissions,
including initialization. This bound is sharp. For fixed positive global
and trigger radii, we give a geometric formula for the leading coefficient
at every horizon. We also characterize the first horizon at which it reaches
its limiting value. When all three radii vary, a uniform bound holds from
the dimension-dependent cutoff onward. Its remainder has optimal order
over the full parameter range. For rational radii, exact feasibility
can be decided by a finite recursion over reconstruction states.
The converses allow arbitrary causal memory.
\end{abstract}

\section{Introduction}
\label{sec:introduction}

How long must a causal quantizer be tested to determine the alphabet
size it needs for indefinite operation? Consider a device that reports
a cumulative distribution at \(d\) ordered thresholds. After each
packet, the receiver must be able to read any of the \(d\) fractions
within a prescribed error. A finer estimate is required whenever the
new vector is close to the last report. Each report thus
determines which inputs will require finer resolution at the next step.

Let \(R\) be the global error tolerance, \(a\) the trigger radius,
and \(r\le R\) the finer tolerance. All distances are measured by
the largest coordinate error. The source can change arbitrarily.
Write \(\BT\) for the minimum alphabet size for \(T\) transmissions,
including the initial report, and \(\Bstar\) for the minimum that
suffices indefinitely. The decoder can interpret each symbol using
the entire preceding symbol history.

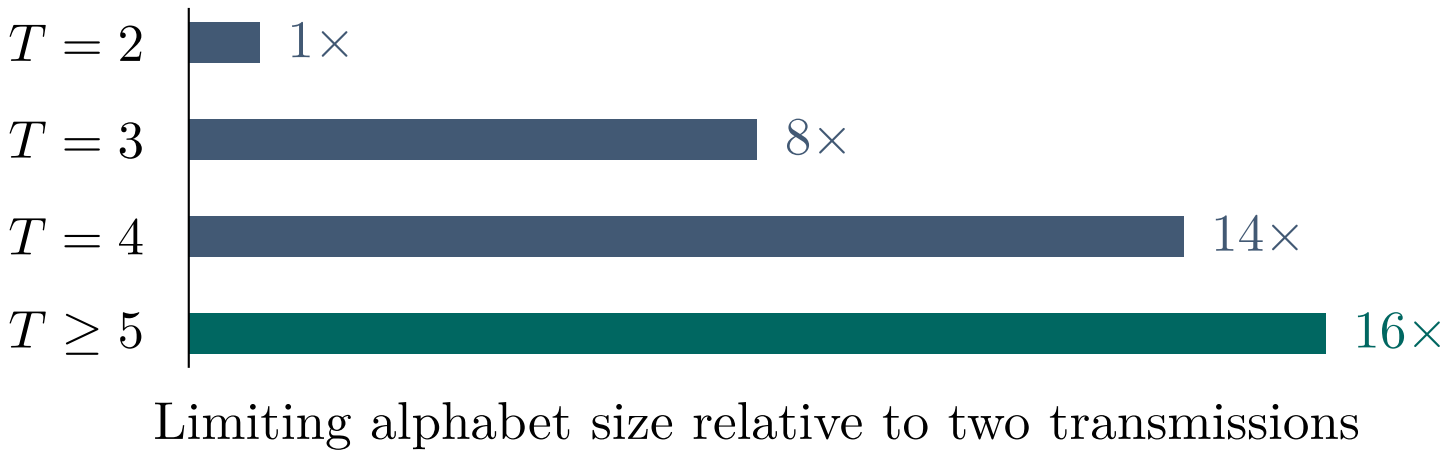
\begin{figure}[tb]
\centering
\begin{tikzpicture}[x=.47cm,y=.64cm,font=\small]
 \definecolor{inkblue}{RGB}{66,89,116}
 \definecolor{deepteal}{RGB}{0,103,97}
 \foreach \y/\h/\v/\col in {3/{2}/1/inkblue,2/{3}/8/inkblue,
   1/{4}/14/inkblue,0/{\ge 5}/16/deepteal}{
   \node[anchor=east] at (-.32,\y) {\(T\ifnum\y=0\relax\else=\fi\h\)};
   \fill[\col] (0,\y-.21) rectangle (\v,\y+.21);
   \node[anchor=west,text=\col] at (\v+.08,\y) {\(\v\times\)};
 }
 \draw[thin] (0,-.36)--(0,3.36);
 \node[anchor=north] at (8,-.49) {Limiting alphabet size relative to two transmissions};
\end{tikzpicture}
\caption{The limit of \(\BT/B_2^\star\) as \(r\downarrow0\) for
\(d=3\), \(R=1/2\), and \(0<a\le1/6\).
Reset counts as the first transmission. The last bar includes indefinite
operation. These ratios compare alphabet sizes before rounding packet
lengths to whole bits (Proposition~\ref{prop:three}).}
\label{fig:horizons}
\end{figure}

A short test can underestimate the cost substantially. Take three
coordinates, \(R=1/2\), and \(0<a\le1/6\). As \(r\) tends to zero,
the five-transmission budget is asymptotically sixteen times the
two-transmission budget. Further transmissions do not change this
leading term (Fig.~\ref{fig:horizons}). The reason is geometric.
Initially the codec can choose reconstructions near the corners of
the ordered domain. Only a small part of each trigger cube then
requires coverage. Subsequent inputs can force the reconstruction
far enough into the interior that the entire cube must be covered.

\subsection{Main results}

The time needed to determine the exact integer budget depends on the
radii. For every real specification a finite horizon suffices.
Yet a single symbol may work for any prescribed number of
transmissions and fail at the very next one, even in dimension one
(Corollary~\ref{exact:delay}). For rational specifications we obtain
an effective horizon bound by reducing the continuous problem to a
finite recursion (Section~\ref{exact:section}).

The leading term admits a sharp bound depending only on dimension.
At fixed positive \(R,a\), Theorem~\ref{th:horizon} gives the
coefficient at every horizon as a geometric optimization. At most
\(2d+1\) transmissions are needed to attain the coefficient for
indefinite operation. In each dimension some parameters require all
\(2d+1\). The proof separates the choice of a reset reconstruction
from the subsequent motion forced by the source. A finite reset menu
achieves the same coefficient as a continuum of reset choices.

When all radii vary, Theorem~\ref{joint:main} gives a uniform
remainder of optimal order from that cutoff onward. The leading cost
counts fine cells in the largest trigger region and coarse cells in
its complement. Section~\ref{sec:finite} shows why a worst-case
volume argument alone cannot settle small budgets.
Section~\ref{sec:computation} reports exact finite examples through
dimension six. The appendices determine the first sufficient horizon
for given radii and evaluate the geometric coefficient.

\subsection{Related work}
\label{sec:related}

\paragraph{Covering and quantization}
Tuncel et al.\ formulate zero-error coding under maximum distortion as
a covering problem on a distortion graph \cite{TKRR02}. This describes
the choice at one decoder history. In our problem each chosen point
also specifies part of the next covering problem. The geometry of
probability vectors and ordered samples is studied in \cite{R11,VG07}.
Classical high-resolution estimates for covering numbers appear in
\cite[Ch.~10]{GL00}. The volume \(1/d!\) of the ordered domain
enters our bounds directly. Which part of it requires fine coverage
depends on the horizon.

\paragraph{Causality and finite horizons}
Previous reconstructions are used in interframe coding and adaptive
quantization \cite{ELS99,KZ05,LN07}. Sarma and Dahleh study finite-rate
signal reconstruction over a finite horizon under an ellipsoidal
constraint on the signal \cite{SD10}. Ghomi, Linder, and Y\"uksel
study zero-delay coding for linear vector Markov sources under expected
quadratic distortion \cite{GLY22}. Here the source can supply any
ordered vector at every step. The decoder's own output changes the
accuracy required on the next step.

Cont and Heidari study deterministic causal quantization under a
pathwise error bound and relate output entropy to process
epsilon-entropy \cite{CH26}. Their adaptive representatives and
local cell counts are particularly relevant. Our cost is the largest
number of output choices at any history. Low entropy can coexist
with a large number of possible outputs. Our two accuracy requirements
also make the set of inputs requiring fine coverage depend on earlier
coding decisions.

\paragraph{Invariant sets and communication}
Invariant covers quantify communication needed to maintain a controlled
state in a prescribed set \cite{GCXJ21}. Invariance feedback entropy
uses the asymptotic growth of the number of choices along paths
\cite{TRZ21}. Here a fixed alphabet must suffice at each step,
including reset. Its cost is sensitive to a single difficult history.
For rational data we first prove an exact discretization, an issue also
encountered in continuous-time verification \cite{HMP92}. Once the
finite cover tests are available, the iteration is the standard
greatest-fixed-point construction for a safety game \cite{EM12}.

\paragraph{Ordered volumes}
The determinant formulas of Steck and their combinatorial variants
give ordered-rectangle probabilities and related counts
\cite{P72,SP02}. We use this geometry to evaluate a trigger volume.
The additional question is how quickly a source can force that volume
regardless of the reset rule.

\section{Model and notation}
\label{sec:model}

For an integer \(d\ge1\), both the source and reconstruction take values in
\[
 \Sd=\{x\in[0,1]^d:x_1\le\cdots\le x_d\}.
\]
All distances are measured by \(\norminf{\cdot}\). At each valid time \(t\),
the deterministic encoder observes the current source vector and its past
observations, and sends one symbol from an alphabet of size at most \(B\).
The decoder reconstructs \(w_t\in\Sd\) immediately from the shared symbol
history. Encoder and decoder may use arbitrary memory. The channel is
noiseless, their histories are synchronized, and timing carries no
information.

Every finite input sequence must satisfy
\begin{align}
 \norminf{x_t-w_t}&\le R, \label{eq:model-global}\\
 \norminf{x_t-w_{t-1}}\le a
 &\ \Longrightarrow\ \norminf{x_t-w_t}\le r
 \qquad(t\ge2). \label{eq:model-local}
\end{align}
Only \eqref{eq:model-global} applies at reset. The trigger and the two
tolerances use closed inequalities. In particular, the trigger is measured
relative to the previous reconstruction.
Every continuation \(x_t\in\Sd\) is admissible, irrespective of the past.

\begin{definition}[Alphabet budget]
\(\Bstar(d,R,a,r)\) is the smallest positive integer \(B\) for which a
deterministic codec satisfies \eqref{eq:model-global}--\eqref{eq:model-local}
for arbitrarily long operation. One codec must work for every finite
input sequence. We write
\(B_T^\star(d,R,a,r)\) for the corresponding minimum when the total
horizon is fixed at \(T\ge1\) transmissions, including reset. The codec
may then depend on \(T\). A missing-data or other reserved value is
additional to this effective alphabet. With \(s\) reserved values, a wire
of \(b\) fixed bits permits \(B=2^b-s\) valid symbols.
\end{definition}

At one decoder history, the possible current reconstructions form a
\emph{menu} of size at most \(B\). Menus can depend on that history, and the
same label can designate different points at different histories. A
\emph{fixed dictionary} instead restricts the union of all menus to at
most \(B\) points, while still permitting history-dependent selection
among them. We always distinguish these two restrictions.

The meaningful range for the asymptotic analysis is
\[
 0<r\le R\le1,\qquad 0\le a\le1.
\]
Radii larger than the domain diameter can be capped at one. If \(r>R\), the
global bound already implies the local one. Finite results will state their
own hypotheses explicitly.

Write \(s_+=\max\{s,0\}\) for the positive part of a scalar. Define
\[
 K(z,a)=\Sd\cap(z+[-a,a]^d),\quad
 M_d=\vol_d(\Sd)=\frac1{d!},\quad
 V_d(a)=\max_{z\in\Sd}\vol_d K(z,a).
\]
The maximum exists by continuity on the compact domain. The volume of the
ordered unit cube follows by partitioning the ordinary cube into its \(d!\)
coordinate orderings, ignoring their measure-zero common boundaries.
For later use define
\[
 q_R=\ceil{\frac1{2R}},
 \qquad G_R=\binom{q_R+d-1}{d}.
\]
Its exact static covering interpretation is established in Lemma~\ref{joint:static}.

The converse arguments use
\(w_t\in\Sd\) at every time, including reset.

\subsection{Static covers and reachable histories}
\label{model:basic-facts}

A global cover imposes a cost at every decoder history, whereas reachability
constrains which local obligations a causal strategy can avoid. The following
two facts will be used in both the finite and asymptotic analyses.

\begin{lemma}[Exact static covering]\label{joint:static}
For every \(R>0\), the minimum number of radius-\(R\)
maximum-coordinate balls, with centers in \(\Sd\), covering \(\Sd\) is
\begin{equation}
 G_R=\binom{q+d-1}{d},\qquad q=\ceil{1/(2R)}.
 \label{joint:G}
\end{equation}
Consequently \(\Bstar(d,R,a,r)\ge G_R\).  For fixed \(d\),
\begin{equation}
 G_R=\frac{M_d}{(2R)^d}+O_d(R^{1-d}),\qquad R\downarrow0.
 \label{joint:Gasymptotic}
\end{equation}
\end{lemma}
\begin{proof}
Partition \([0,1]\) into \(q\) equal intervals and use all
nondecreasing \(d\)-tuples of their midpoints.  There are \(G_R\)
such tuples, and scalar quantization preserves order and has error
\(1/(2q)\le R\).  If \(q\ge2\), use the \(q\) equally spaced
scalar points from zero to one as a packing.  Their spacing is
\(1/(q-1)>2R\), so distinct nondecreasing tuples cannot share a
radius-\(R\) reconstruction.  This gives the matching lower bound.
The case \(q=1\) is immediate.  At any fixed causal history every
next input remains admissible, so the same lower bound applies there.
Finally, \(q=(2R)^{-1}+O(1)\) and
\(\binom{q+d-1}{d}=q^d/d!+O_d(q^{d-1})\).
\end{proof}

\begin{lemma}[Steering]\label{joint:steering}
Suppose \(r<a\).  For every feasible deterministic strategy, every
target \(y\in\Sd\), and every reachable reconstruction \(z\), a finite
legal continuation produces a reconstruction within \(r\) of \(y\).
This conclusion does not require \(a\ge R\).
\end{lemma}
\begin{proof}
Put \(\delta=\norminf{y-z}\).  If \(\delta\le a\), input \(y\)
triggers the local guarantee.  Otherwise choose
\(x=z+(a/\delta)(y-z)\).  Convexity gives \(x\in\Sd\), and
\(\norminf{x-z}=a\), so the next reconstruction satisfies
\[
 \norminf{w-y}\le \norminf{w-x}+\norminf{x-y}
 \le r+\delta-a.
\]
Thus each step outside the radius-\(a\) neighborhood decreases the
distance by at least \(a-r>0\).  At most
\(\ceil{(\delta-a)_+/(a-r)}+1\) inputs suffice.  There is a reachable
reconstruction after reset.  Although the continuation is described
adaptively, determinism makes it an ordinary finite input sequence for
each fixed proposed strategy. A guarantee for all sequences covers it.
\end{proof}

\section{When does the exact budget stabilize?}
\label{exact:section}

The reset cost is \(B_1^\star=G_R\). To see how late a larger alphabet
can first be needed, consider a decoder with only one symbol. Its entire
output sequence is fixed before any inputs are received.

\subsection{An arbitrarily late change in the optimum}

\begin{proposition}[One symbol at a finite horizon]\label{finite:one-symbol}
If \(R<1/2\), one symbol fails at reset. Suppose \(R\ge1/2\).
If \(r\ge\min\{a,1/2\}\), one symbol suffices indefinitely.
Otherwise, for every \(d\ge1\) and \(T\ge2\),
\begin{equation}\label{eq:one}
 \BT=1\quad\Longleftrightarrow\quad
 1-R+(T-1)(a-r)\le r .
\end{equation}
\end{proposition}
\begin{proof}
Every coordinate of every output must lie in \([1-R,R]\), since any
input may follow the unique symbol history. This proves the reset
claim. The constant midpoint works in the second case.

Now let \(r<\min\{a,1/2\}\). Fix one coordinate of the previous
output and denote it by \(z\). The projection of the local input set
is the full interval
\([\,\max(0,z-a),\min(1,z+a)\,]\).
Both endpoints are attained by shifting all coordinates by the same
amount and clipping to the unit interval. Convexity gives the points
between them. For a next output to exist, this interval must have
length at most \(2r<\min\{2a,1\}\). Hence
\[
 z\le 2r-a \qquad\text{or}\qquad z\ge 1-2r+a .
\]
Reflect the scalar coordinate if necessary so that the first alternative
holds at reset. The interval is then \([0,z+a]\).
The next coordinate \(z'\) must satisfy
\(z+a-r\le z'\le r\). Since \(r<1-2r+a\), it must again be
in the lower range if another transmission follows. Starting from
\(z\ge1-R\) gives the necessity of \eqref{eq:one}.

Conversely, at time \(t\) set every coordinate equal to
\(s_t=1-R+(t-1)(a-r)\). Under \eqref{eq:one}, these values lie
in \([1-R,r]\subseteq[1-R,R]\). For \(t\ge2\) the local inputs
have coordinates between zero and \(s_{t-1}+a=s_t+r\). The output
therefore meets both bounds.
\end{proof}

\begin{corollary}[Arbitrary delay]\label{exact:delay}
Given any integer \(L\ge1\), let
\[
 d=1,\qquad R=7/8,\qquad a=1/4,\qquad r=a-1/(8L).
\]
Then \(\BT=1\) for \(T\le L\), and \(\BT=\Bstar=2\) for \(T>L\).
\end{corollary}
\begin{proof}
Equation~\eqref{eq:one} gives \(T\le L\) for \(T\ge2\).
Reset always needs just one output. To run indefinitely, reset at
\(1/2\), bisect each local interval, and use the two midpoints.
The error on that interval is at most \(a/2\le r\). Clip both
midpoints to \([1/8,7/8]\). Any error increased by clipping is
at most \(1/8\le r\). Either output meets the global bound.
\end{proof}

\subsection{Eventual equality for real radii}

\begin{theorem}[Exact stabilization]\label{exact:compact}
For every fixed real specification in Section~\ref{sec:model},
\(\Bstar=\sup_{T\ge1}\BT\). In particular, \(\BT=\Bstar\)
for all sufficiently large \(T\).
\end{theorem}
\begin{proof}
Fix a budget \(B\) feasible at every finite horizon. Allow repeated
entries in a tuple of \(B\) reconstructions. Start with \(L_0=\Sd\).
Keep \(z\in L_j\) in \(L_{j+1}\) if a tuple in \(L_j^B\) covers
\(\Sd\) at radius \(R\) and \(K(z,a)\) at radius \(r\).
The set \(L_j\) consists exactly of states admitting \(j\) more
transmissions. Indeed, after choosing an output, every continuation is
possible. Conversely, a continuation can be attached separately to
each selected output. Truncation justifies retaining only states in \(L_j\).

Both cover tests are closed. The distance to the nearest tuple entry
is continuous in the input and the tuple. Also \(K(z,a)\) varies
continuously in Hausdorff distance. To see this, clip each coordinate
of a point of \(K(z,a)\) to the corresponding interval for \(K(z',a)\).
The endpoints are ordered, so the resulting point is ordered and moves
by at most \(\norminf{z-z'}\). Interchanging the centers proves the
claim. Projection from a compact product now gives compactness of
\(L_{j+1}\) by induction.

Each \(L_j\) is nonempty by feasibility at horizon \(j+1\), including
reset. The nested intersection \(L_\infty\) is therefore nonempty.
For any \(z\in L_\infty\), the valid tuples in \(L_j^B\) form nested
nonempty compact sets. Their intersection gives a valid tuple in
\(L_\infty^B\). Fix one such tuple per state. Any one of them can also
be used at reset, where only global coverage is required. This gives
one indefinite code. The reverse inequality follows by truncation.
Finally \(\BT\) is nondecreasing, integer valued, and bounded by
\(G_r\). It must eventually be constant.
\end{proof}

For rational data the stabilization horizon can be bounded effectively.
We give the reduction in full because a finite search over arbitrarily
chosen outputs could miss a feasible real-valued code. For the grid reduction and the half-grid test, see also \cite{Liang2026}.
The finite recursion below tracks the number of transmissions remaining,
including the separate reset test.

\subsection{A budget-preserving integer reduction}
\label{exact:integerization}

Let $R,a,r$ be rational, with $R\ge r>0$ and $a\ge0$, and choose a positive
integer $L$ clearing their denominators.  Put
\begin{equation}
 N=L,\qquad \rho=LR,\qquad \alpha=La,\qquad \eta=Lr,
 \label{exact:scale}
\end{equation}
so that these quantities are integers.  Write
\[
 \mathcal S_{d,N}=\{x\in[0,N]^d:x_1\le\cdots\le x_d\},\qquad
 V=\mathcal S_{d,N}\cap\mathbb Z^d.
\]
The scaled error conditions use $(\rho,\alpha,\eta)$ in place of
$(R,a,r)$.  A \emph{menu} at a decoder history is the set of reconstructions
available through the next transmitted symbol. It has at most $B$ elements.
The reset menu is subject only to the global error bound.

\begin{theorem}[Exact integer reduction]
\label{exact:integer-reduction}
For the deterministic, immediate-decoding model with arbitrary source
continuations and reconstructions in $\mathcal S_{d,N}$, the following are
equivalent.
\begin{enumerate}
 \item A feasible codec with alphabet budget $B$ exists, allowing real
 reconstructions and arbitrary encoder and decoder histories.
 \item A feasible codec with the same budget exists whose reconstructions
 belong to $V$ and whose nonreset menu depends only on the previous
 reconstruction.  A separate fixed reset menu suffices.
\end{enumerate}
For a fixed finite horizon, the same equivalence holds with menus allowed
to depend additionally on the time index.
\end{theorem}

\begin{proof}
Only the first implication requires proof.  A reachable \emph{joint
history} records a past input sequence and the induced encoder and decoder
states.  Retaining the encoder's private state in this definition avoids
assuming that its decisions depend only on the message history.

Fix such a nonreset history $h$, with last reconstruction $z$, and let
$W_h$ contain the next reconstructions that actually occur for at least
one legal next input.  Symbols never used from this history may be
discarded, so $|W_h|\le B$ and every $w\in W_h$ is reachable.  Let
$\gamma<1$ be the largest fractional part among the coordinates of $z$
and the finitely many vectors in $W_h$.  On $[0,1]$, define
\[
 f(t)=
 \begin{cases}
  0,&0\le t\le\gamma,\\
  (t-\gamma)/(1-\gamma),&\gamma\le t\le1,
 \end{cases}
 \qquad f(t+n)=f(t)+n\quad(n\in\mathbb Z).
\]
When $\gamma=0$, this is the identity.  The map is continuous,
nondecreasing and surjective, fixes every integer, and maps every listed
coordinate to its floor.  For every integer $q\ge0$,
\begin{equation}
 |u-v|\le q\quad\Longrightarrow\quad |f(u)-f(v)|\le q.
 \label{exact:integer-bound-preservation}
\end{equation}
Indeed, apply monotonicity to $v-q\le u\le v+q$ and use integer
equivariance.  In particular, all three scaled distance bounds are
preserved coordinatewise.

Set $s=\lfloor z\rfloor$, where the floor is coordinatewise.  For an
arbitrary new input $y\in\mathcal S_{d,N}$, let $\ell_i$ be the leftmost
preimage of $y_i$ under the restriction of $f$ to $[0,N]$.  These preimages
exist and satisfy $\ell_1\le\cdots\le\ell_d$.  If
$\norminf{y-s}>\alpha$, use $x_i=\ell_i$.  Otherwise use
\begin{equation}
 x_i=\min\{z_i+\alpha,\max\{z_i-\alpha,\ell_i\}\}.
 \label{exact:clipped-lift}
\end{equation}
The latter operation preserves coordinate order because each of the three
sequences involved is nondecreasing.  It stays in $[0,N]$, since
$\ell_i\in[0,N]$ and the clipping interval contains $z_i\in[0,N]$.
Moreover, $f(x_i)=y_i$.  For example, if $\ell_i<z_i-\alpha$,
monotonicity and the new local condition give
\[
 y_i=f(\ell_i)\le f(z_i-\alpha)=s_i-\alpha\le y_i,
\]
so clipping to that endpoint leaves the image unchanged. The other
endpoint is treated in the same way.  Thus $f(x)=y$, and whenever the
new local condition is triggered, $\norminf{x-z}\le\alpha$.

Append $x$ to the selected original history.  The original codec chooses
some $w\in W_h$.  Its floored output $f(w)=\lfloor w\rfloor$ satisfies
the global condition at $y$ by \eqref{exact:integer-bound-preservation},
and the fine condition whenever triggered, by
\eqref{exact:clipped-lift}.  The floored menu therefore covers every real
input at state $s$.

Let $S\subseteq V$ be the set of floors of all reachable original
reconstructions.  This set is finite.  For each $s\in S$, choose one
reachable joint history whose last reconstruction has floor $s$, and
apply the preceding construction.  Every selected menu has at most $B$
entries, all in $S$, because its original children are reachable.
The construction also applies to the reset menu, with no previous state
and no local clipping.  It gives a global cover with at most $B$ entries
in $S$.

These closed menus define a new indefinitely feasible codec.  Choosing a
different representative original history after each transition is
legitimate because all source continuations are allowed, and the error
requirements depend on the past only through the last reconstruction.
The new codec need not reproduce the original trajectory or hidden state.
For a finite horizon, select representatives separately for each time
layer. The same proof then respects the remaining horizon.
\end{proof}

Theorem~\ref{exact:integer-reduction} preserves feasibility and the
alphabet budget.  It does not preserve a source distribution, mean
distortion, or individual reconstruction trajectories.  In particular,
it does not assert an equivalence for constrained source dynamics or for
constraints depending on an unobserved true past input.

\subsection{An exact finite input set and the winning-state recursion}
\label{exact:finite-game}

The integer reduction restricts the outputs but still requires coverage
of a continuous input domain.  The following probe set makes that last
requirement finite without discretization error.

Define the ordered half-grid
\begin{equation}
 P=\{p\in\{0,\tfrac12,1,\ldots,N\}^d:p_1\le\cdots\le p_d\}.
 \label{exact:probes}
\end{equation}
The state and probe counts are
\begin{equation}
 |V|=\binom{N+d}{d},\qquad |P|=\binom{2N+d}{d}.
 \label{exact:counts}
\end{equation}

\begin{lemma}[Completeness of the half-grid]
\label{exact:half-grid}
For an integer previous reconstruction and an integer menu, the global
and conditional fine constraints hold on $\mathcal S_{d,N}$ if and only if
they hold on $P$.  The same statement holds for the reset cover.
\end{lemma}

\begin{proof}
For an integer state and output, every scalar endpoint of a trigger or
coverage interval is an integer.  Map each integer input coordinate to
itself and each noninteger coordinate to the midpoint of its open unit
interval.  This common nondecreasing map preserves coordinate order and
every comparison with an integer endpoint, including equality.
Consequently it preserves the trigger condition and the acceptability of
every candidate output.  Each real input is therefore equivalent to a
probe in $P$ for all the menu tests simultaneously.
\end{proof}

For $z\in V$ and $p\in P$, set
\[
 e_z(p)=
 \begin{cases}
  \eta,&\norminf{p-z}\le\alpha,\\
  \rho,&\norminf{p-z}>\alpha.
 \end{cases}
\]
Because $\eta\le\rho$, requiring one output to have error at most
$e_z(p)$ imposes both original conditions.  For $K\subseteq V$, let
$\tau_z(K)$ be the minimum size of a set $C\subseteq K$ such that
\[
 \forall p\in P\quad\exists w\in C:
 \norminf{p-w}\le e_z(p).
\]
Set this minimum to $+\infty$ if there is no cover.  Define
$\tau_{\mathrm{reset}}(K)$ in the same way, using the constant radius
$\rho$.  A state test therefore asks for one menu that covers every
probe. Only the selected member of that menu depends on the current
input.  Restricting the menu to $K$ enforces that its outputs remain
available for subsequent transmissions.  For a fixed budget $B$, iterate
\begin{equation}
 K_0=V,\qquad
 K_{n+1}=\{z\in K_n:\tau_z(K_n)\le B\}.
 \label{exact:iteration}
\end{equation}
The sets decrease, and stabilize after at most $|V|$ strict deletion
rounds.  Denote the stable set by $K_\infty$.

\begin{theorem}[Exact rational feasibility]
\label{exact:feasibility}
A feasible arbitrary-history real-output codec with budget $B$ exists
if and only if
\begin{equation}
 \tau_{\mathrm{reset}}(K_\infty)\le B.
 \label{exact:reset-test}
\end{equation}
For a total horizon of $T\ge1$ transmissions, including reset, the
corresponding condition is
\begin{equation}
 \tau_{\mathrm{reset}}(K_{T-1})\le B.
 \label{exact:finite-horizon}
\end{equation}
\end{theorem}

\begin{proof}
By Theorem~\ref{exact:integer-reduction}, feasibility implies the
existence of a reachable integer set $S$ with a valid reset cover and
closed menus of size at most $B$.  If $S\subseteq K_n$, those menus
witness $\tau_z(K_n)\le B$ for every $z\in S$.  Induction gives
$S\subseteq K_n$ for every $n$, and hence $S\subseteq K_\infty$.
Its reset cover proves \eqref{exact:reset-test}.

Conversely, choose a reset cover into $K_\infty$ and a menu witnessing
$\tau_z(K_\infty)\le B$ for every $z\in K_\infty$.  The encoder
transmits the index of an acceptable menu member.  All transitions remain
in $K_\infty$, and Lemma~\ref{exact:half-grid} extends probe coverage
to every real input.  This proves indefinite feasibility.

Inductively, $K_n$ consists precisely of the integer states from which
$n$ additional transmissions can be guaranteed.  To see why the
intersection with $K_n$ in \eqref{exact:iteration} loses no state, any
strategy valid for $n+1$ steps can be truncated to $n$ steps.  Conversely,
a menu into $K_n$ can be followed by the $n$-step continuation assigned
to whichever member is selected.  Applying the
finite-horizon version of Theorem~\ref{exact:integer-reduction}, with
one transmission already used for reset, gives
\eqref{exact:finite-horizon}.
\end{proof}

\begin{corollary}[Invariant-set characterization]
\label{exact:variational}
For rational specifications scaled as in \eqref{exact:scale},
\begin{equation}
 \Bstar(d,R,a,r)=
 \min_{\varnothing\ne K\subseteq V}
 \max_{z\in K}\tau_z(K).
 \label{exact:variational-value}
\end{equation}
In particular, a budget $B$ is feasible indefinitely if and only if
$K_\infty\ne\varnothing$.  The minimum is attained, and an optimal
codec needs at most $|V|$
nonreset reconstruction states.  Here invariance means that each chosen
menu takes values in $K$.
\end{corollary}
\begin{proof}
Every menu satisfying a nonreset state test is also a global cover,
because $\eta\le\rho$.  Hence, for nonempty $K$,
\[
 \tau_{\mathrm{reset}}(K)\le\tau_z(K)\qquad(z\in K).
\]
For any $K$ with finite displayed cost, choose minimizing state menus
in $K$ and use any one of them at reset.  They define a feasible codec
whose budget is that cost.
Conversely, the integer reduction associates to any feasible codec a
nonempty finite set $S\subseteq V$ with reset and state menus no larger
than its budget.  Thus the displayed minimum is no larger than
$\Bstar$.  There are finitely many subsets of $V$, and $K=V$ has finite
cost because the full integer grid covers every input within $1/2\le\eta$.
This also proves attainment and the state bound.
At a nonempty stable set, any one of its menus passes the reset test.
An empty set cannot pass it.  Theorem~\ref{exact:feasibility} therefore
gives the stated criterion in terms of $K_\infty$.
\end{proof}

Equation~\eqref{exact:variational-value} separates the choice of reconstruction
states from the choice of a covering menu at each state.  Minimizing a single state's menu over
all of $V$ does not ensure that its outputs admit further menus at the
same budget.  Maximizing over all states of $V$ can instead charge for
states that an optimal codec avoids.  Reset adds no extra
alphabet cost once a nonempty invariant set is available.  The explicit
reset test in \eqref{exact:finite-horizon} is still needed at a finite
horizon, because the intermediate set $K_{T-1}$ need not yet be invariant.

\begin{remark}[Reset before a finite continuation]
\label{exact:reset-example}
Take $d=1$, $(N,\rho,\alpha,\eta)=(10,3,2,1)$, and $B=2$.
A globally covering menu must have a low output at most $3$ and a high
output at least $7$.  Their fine intervals have radius one and are
disjoint.  At any integer state $1\le z\le9$, the trigger interval
has length at least three, so it cannot be covered by this disconnected
pair of length-two intervals.  At $z=0$ and $z=10$, respectively, the
menus $\{1,7\}$ and $\{3,9\}$ do satisfy all requirements.
Thus $K_1=\{0,10\}$ is nonempty, but it admits no radius-three reset
cover because input $5$ is uncovered.  A two-step codec at budget two is
therefore infeasible, despite the existence of states admitting one
further transmission.
\end{remark}

The set $K_\infty$ is the greatest subset of integer reconstructions
supporting closed menus at budget $B$.  A codec need not visit every point
of this set, but it must be able to reset into it.  Thus a cover from the
full candidate set $V$ is only the first test. Some outputs in such a
cover may be deleted when their own continuation requirements are examined.
Conversely, states outside the retained set need never be visited by a
feasible codec.  The finite analytic regimes in Section~\ref{sec:finite}
make this distinction explicit.

\begin{corollary}[Decidability and a finite failure horizon]
\label{exact:decidability}
For every rational specification, exact finite enumeration decides
$\Bstar(d,R,a,r)$.  If budget $B$ is infeasible indefinitely, it is
already infeasible for some horizon of at most $|V|+1$ transmissions
from reset, even when arbitrary real-output histories are allowed.
Equivalently,
\begin{equation}
 B_T^\star(d,R,a,r)=\Bstar(d,R,a,r)
 \qquad\text{for all }T\ge |V|+1.
 \label{exact:horizon-stabilization}
\end{equation}
\end{corollary}

\begin{proof}
Each cover problem in \eqref{exact:iteration} is finite.  A sufficiently
large budget is feasible because the full integer grid gives a static cover
within radius $1/2\le\eta$.  The failure-horizon statement follows
from stabilization and \eqref{exact:finite-horizon}.
The equivalence holds for every integer budget $B$, so it also gives
\eqref{exact:horizon-stabilization}.  This is a uniform upper bound on
the required horizon, not a claim that the bound is sharp.
\end{proof}

With $s$ reserved symbols in addition to valid
observations, the minimum fixed packet length is $\ceil{\log_2(\Bstar+s)}$ under the stated
fixed-packet model.  No entropy-coding interpretation is needed.

\section{How many transmissions determine the leading term?}
\label{sec:horizon}

Fix \(d,R,a\) with \(a>0\), and let \(r\) decrease to zero.
The first transmission costs \(G_R\) symbols regardless of \(r\).
For \(T\ge2\), set \(n=T-2\) and define
\begin{align}
 g_n(z)&=\max_{y\in K(z,na)}v(y),\qquad v(y)=\vol_d K(y,a),\label{eq:g}\\
 H_T&=\max_{x\in\Sd}\ \min_{z\in K(x,R)}g_n(z).\label{eq:h}
\end{align}
The order of the choices matters. The source supplies the reset input
\(x\). The codec chooses its reconstruction \(z\). The source then has
\(n\) transmissions to move the decoder toward a center \(y\) with a
large trigger region. The last transmission must cover that region.
Write \(H_\infty=V_d(a)\) and \(B_\infty^\star=\Bstar\).

\begin{theorem}[Finite-horizon coefficient and sharp cutoff]\label{th:horizon}
As \(r\downarrow0\), uniformly for \(2\le T\le\infty\),
\begin{equation}\label{eq:horizon}
 (2r)^d\BT=H_T+O_{d,R,a}(r).
\end{equation}
The coefficients are nondecreasing, and
\begin{equation}\label{eq:cutoff}
 H_T=V_d(a)\quad\text{whenever}\quad
 T\ge 2+\min\{\ceil{R/a},\,2d-1\}.
\end{equation}
For each dimension there are fixed \(R,a\) with
\(H_{2d}<V_d(a)\). Thus \(2d+1\) is the smallest cutoff valid
for all positive \(R,a\) in dimension \(d\).
\end{theorem}

\subsection{From continuous reset choices to a finite menu}

The inner minimum in \eqref{eq:h} allows an arbitrary reconstruction
for each reset input. To attain the coefficient, these choices must be
replaced by a finite menu whose cost is of lower order than \(r^{-d}\).

\begin{lemma}[Finite reset cover]\label{lem:net}
Suppose \(A\subseteq\Sd\) is compact and its radius-\(R\) balls
cover \(\Sd\). For \(0<\epsilon\le R\), there is a radius-\(R\)
cover with centers in \(\Sd\) within \(\epsilon\) of \(A\), of size at most
\[
 2^d\ceil{1/\epsilon}^{d-1}\ceil{1/(2R)}.
\]
\end{lemma}
\begin{proof}
Cover the unit cube by closed product boxes. Use \(\ceil{1/\epsilon}\)
equal subdivisions in each of the first \(d-1\) coordinates and
\(\ceil{1/(2R)}\) in the last. In each box meeting \(A\), take the
smallest axis-parallel box containing its intersection with \(A\).
Retain the corners of this smaller box. Each corner is within
\(\epsilon\) of a point in the intersection attaining its last coordinate.

Each side has length at most \(2R\). The radius-\(R\) intervals about
its endpoints therefore overlap and cover the side extended by \(R\)
at each end. Taking products shows that the corners cover every point
previously covered by the intersection. Finally sort each corner.
Sorting cannot increase its maximum distance to any ordered vector.
Indeed, if \(u_i-c\le w_i\le u_i+c\) for ordered \(u\), the same
inequalities hold for the order statistics of \(w\).
Both coverage and proximity to \(A\) are preserved.
\end{proof}

\begin{lemma}[Volume and grid estimates]\label{joint:grid}
For \(a>0\) and \(z,y\in\Sd\),
\begin{equation}\label{joint:centerlip}
 |v(z)-v(y)|\le 2d(2a)^{d-1}\norminf{z-y}.
\end{equation}
Partition space into half-open product cells of side \(h\), using the
same grid on each axis. Let \(N_h(E)\) count the cells meeting \(E\).
For \(0<h\le2\) and \(0\le a\le1\),
\begin{align}
 h^dN_h(K(z,a))&\le v(z)+C_d h(a+h)^{d-1},\label{joint:gridbound}\\
 h^dN_h(\Sd\setminus K(z,a))&\le M_d-v(z)+C_d h .\label{eq:complement}
\end{align}
Each cell gives a legal reconstruction with error at most \(h/2\).
\end{lemma}
\begin{proof}
Translate the trigger cube one coordinate at a time. The two changed
slabs at each step have total volume at most
\(2(2a)^{d-1}\norminf{z-y}\). Intersecting with \(\Sd\) cannot
increase their volume.

The union of cells meeting \(K(z,a)\) lies in a box of side \(2a+2h\).
The domain and trigger box together are described by \(3d+1\)
inequalities. These impose the two outer endpoints, the \(d-1\) order
relations, and the \(2d\) trigger bounds. An excess point violates at
least one inequality by at most \(2h\). With the other coordinates
fixed, the corresponding strip has length at most \(2h\) in one
coordinate. This proves \eqref{joint:gridbound}. For the complement,
an excess point and a point of the complement in its cell differ in
the truth of at least one of the same inequalities. The union now lies
in \([-h,1+h]^d\), which gives \eqref{eq:complement}.
Cell midpoints clipped to the unit cube are ordered whenever the cell
meets an ordered input. This gives the error bound, including points
on grid boundaries.
\end{proof}

\subsection{Proof of the coefficient and the cutoff}

\begin{proof}[Proof of Theorem~\ref{th:horizon}]
The clipping argument in Theorem~\ref{exact:compact} applies to every
radius, including \(na\). Together with \eqref{joint:centerlip} it
gives continuity of the extrema in \eqref{eq:g}--\eqref{eq:h} and
the same Lipschitz bound for \(g_n\) as for \(v\). Compactness gives
attainment. Increasing \(n\) can only increase \(g_n\) and \(H_T\).

\emph{Converse for fixed \(T\).}
Present a maximizing reset input \(x\) in \eqref{eq:h}. Whatever
the actual output \(z\), choose \(y\in K(z,na)\) with
\(v(y)=g_n(z)\ge H_T\). At each of the next \(n\) steps, move
the input from the preceding reconstruction toward \(y\) along the
segment by the smaller of \(a\) and the remaining distance.
As in Lemma~\ref{joint:steering}, the distance after step \(j\) obeys
\begin{equation}\label{eq:shortsteer}
 \delta_{j+1}\le(\delta_j-a)_++r,\qquad
 \delta_j\le(n-j)a+jr\quad (0\le j\le n),
\end{equation}
where the second inequality follows by induction from \(\delta_0\le na\)
and the recurrence is used for \(j<n\). At the final history the
trigger volume is at least \(H_T-O_d(nr)\). A single reconstruction
covers at most \((2r)^d\) of this volume.

\emph{Achievability for fixed \(T\).}
The compact set \(A=\{z:g_n(z)\le H_T\}\) gives a radius-\(R\)
cover by \eqref{eq:h}. Apply Lemma~\ref{lem:net} with \(\epsilon=r\).
This gives \(O_{d,R}(r^{1-d})\) centers \(c\), each with
\(g_n(c)\le H_T+O_d(r)\). Use this same menu at reset and for
every nonlocal input. At state \(w\), add the midpoints from
\eqref{joint:gridbound} with \(h=2r\) for local inputs.

Before each transmission after reset, at most \(j\le n\) consecutive
local steps have followed the last use of a coarse center \(c\).
Then \(\norminf{w-c}\le j(a+r)\). Moving \(w\) toward \(c\)
by at most \(jr\) places it in \(K(c,na)\).
Thus \(v(w)\le H_T+O_d((n+1)r)\). The two menus together give
the required upper bound, including the case \(n=0\).

\emph{Cutoff.}
If \(na\ge R\), choose a maximizer of \(v\) as the reset input.
It is within \(na\) of every admissible reset output. For the other
bound we show that a maximizer lies within \((2d-1)a\) of every
given \(z\). If \(a\le 1/(2d)\), set
\[
 y_i=(1-2da)z_i+(2i-1)a,\qquad 1\le i\le d .
\]
The entire trigger cube lies in \(\Sd\), and
\(\norminf{y-z}\le(2d-1)a\).
If \(1/(2d)<a<1/2\), clip a maximizing center into \([a,1-a]^d\).
This can only enlarge its in-domain intervals. Its distance to \(z\)
is at most \(1-a\le(2d-1)a\). For \(a\ge1/2\) use the midpoint
in every coordinate. This proves \eqref{eq:cutoff}.

\emph{Uniformity and sharpness.}
A fixed coarse cover and the state-dependent fine grid above give an
indefinite code with scaled budget at most \(V_d(a)+O_{d,R}(r)\).
For \(T\ge2d+1\), use \(B_{2d+1}^\star\le\BT\le\Bstar\).
Only finitely many smaller horizons remain, proving uniformity.

Finally, let \(0<a\le1/(2d)\) and \(R=1-a/2\).
The constant vector with entries \(a/2\) is admissible for every reset
input. At \(T=2d\), every \(y\) reachable in \eqref{eq:g} from
this vector has \(y_d\le(2d-3/2)a\). A full cube requires
\(y_1\ge a\) and successive gaps at least \(2a\), hence
\(y_d\ge(2d-1)a\). Compactness gives \(H_{2d}<V_d(a)\).
\end{proof}

\subsection{A factor of sixteen in dimension three}

\begin{proposition}\label{prop:three}
For \(d=3\), \(R=1/2\), and \(0<a\le1/6\),
\[
 (H_2,H_3,H_4,H_5)=a^3(1/2,4,7,8),\qquad H_T=8a^3\quad(T\ge5).
\]
\end{proposition}
\begin{proof}
\emph{Upper bounds.}
Rounding each coordinate to zero or one at threshold $1/2$ gives the four ordered reset centers $000,001,011,111$ (writing $001$ for $(0,0,1)$, for example). For $n=T-2=0,1,2$, a point within $na$ of $000$ has its trigger region in the ordered cube of side $(n+1)a$. Its volume is at most $((n+1)a)^3/6$. Reflection and reversal handle $111$.

Near $001$, the first two trigger intervals are in $[0,(n+1)a]$. The last has length at most $a$ for $n=0$ and at most $2a$ otherwise. For $n=0$ the first two coordinates have ordered area $a^2/2$. For $n=1,2$, extend each of their intervals to length $2a$ within the allowed range. Moving the first to the left edge and the second to the right edge can only increase the ordered area. That area is
\[
 4a^2-\tfrac12(3-n)^2a^2 .
\]
The subtracted triangle is precisely the part with the first coordinate larger than the second. The reflected center $011$ gives the same bound. For $n\ge3$ the full volume $(2a)^3$ is an upper bound.

\emph{Lower bounds.}
Every reset reconstruction $w$ of $001$ satisfies $w_1\le w_2\le1/2\le w_3$. For $n=0$, use intervals of length $a$ in the two half-domains. For $i=1,2$ start them at $\max(0,w_i-a)$, and for $i=3$ start at $\max(1/2,w_3-a)$. The first two starts are ordered, so ordered offsets in $[0,a]^2$ give area at least $a^2/2$. The third interval contributes another factor $a$.

For $n=1,2,3$, set $y_1=\max(a,w_1-na)$ and $y_3=\min(1-a,w_3+na)$. Choose
\[
 y_2\in[y_1+(n-1)a,\,y_3-2a]\ \cap\ [w_2-na,\,w_2+na].
\]
Indeed, $y_3-y_1\ge\min\{1-2a,1/2+(n-1)a,2na\}\ge(n+1)a$. Also $y_1+(n-1)a\le w_2+na$ and $y_3-2a\ge w_2-na$. Thus $y$ is admissible. All intervals have length $2a$, the last is separated, and the lost area in the first pair is at most $(3-n)^2a^2/2$. This gives all three lower bounds. Monotonicity completes the calculation.
\end{proof}

Here the fifth transmission already determines the leading term.
The universal bound in dimension three is seven. Appendix~\ref{app:threshold}
characterizes the first sufficient horizon for a given \(R,a\).

\section{A uniform bound when the radii vary}
\label{sec:joint}

When \(R\) and \(a\) vary with \(r\), the cost of global coverage can
be as large as the cost of fine coverage. Write
\begin{equation}
 F=\mathcal F_d(R,a,r)=
 \frac{M_d-V_d(a)}{(2R)^d}+\frac{V_d(a)}{(2r)^d}.
 \label{joint:F}
\end{equation}
This counts the largest trigger region at the fine resolution and its
complement at the coarse resolution. We now control the error uniformly,
including paths on which the trigger region shrinks.

\begin{theorem}[Uniform bound with optimal remainder order]\label{joint:main}
For each \(d\ge1\), there is a constant \(C_d\) such that whenever
\(0<r\le R\le1\) and \(0\le a\le1\),
\begin{equation}\label{eq:uniform}
 F-C_d(1+F^{1-1/d})\le B_{2d+1}^\star
 \le\Bstar\le F+C_d(1+F^{1-1/d}).
\end{equation}
In particular, \(\BT/F\to1\) uniformly over \(T\ge2d+1\), including
indefinite operation, as \(F\to\infty\) at fixed \(d\).
The remainder cannot be reduced to \(o(F^{1-1/d})\) uniformly
over the radii.
\end{theorem}
\begin{proof}
\emph{Upper bound.}
At any preceding reconstruction \(w\), use fine cells of side \(2r\)
meeting \(K(w,a)\) and coarse cells of side \(2R\) meeting its complement
in \(\Sd\). Use the corresponding cell midpoint for each input, clipped
as in Lemma~\ref{joint:grid}. The two counts in that lemma give a menu
of size at most
\begin{equation}\label{eq:split}
 \frac{M_d-v(w)}{(2R)^d}+\frac{v(w)}{(2r)^d}
 +O_d\bigl(R^{1-d}+(1+a/r)^{d-1}\bigr).
\end{equation}
The main expression increases weakly with \(v(w)\), so it is at most
\(F\). Every output is a legal next state, and any such menu also
covers at reset.

\emph{Lower bound.}
After reset choose a maximizing center within \((2d-1)a\) of the
actual output, as in the proof of Theorem~\ref{th:horizon}.
Use \eqref{eq:shortsteer} with \(n=2d-1\). Just before transmission
\(2d+1\) the reconstruction \(w\) is within \((2d-1)r\) of the
target. Hence
\[
 0\le V_d(a)-v(w)\le C'_d ra^{d-1}
\]
by \eqref{joint:centerlip} for \(a>0\). For \(a=0\) the volume
difference is zero at every state and no steering is needed.

Collect all menu entries that lie within \(r\) of some point of
\(K(w,a)\). They must cover that set at radius \(r\). None can
serve any input outside \(K(w,a+r+R)\) even at radius \(R\).
The other entries must cover this exterior. Thus
\begin{equation}\label{eq:exterior}
 B_{2d+1}^\star\ge
 \frac{v(w)}{(2r)^d}+
 \frac{M_d-\vol_d K(w,a+r+R)}{(2R)^d},
\end{equation}
where \(w\) is obtained for an optimal code.
Increasing a radius by \(\delta\) adds at most \(2d\delta\) in
volume, by the face strips inside the unit cube. Since \(r\le R\),
the loss from \eqref{joint:F} is bounded by the same error order
as in \eqref{eq:split}. The factor \(a^{d-1}\) in the volume
estimate controls this loss even as \(a\) tends to zero.

To express both bounds in terms of \(F\), observe that
\[
 F\ge M_d/(2R)^d,\qquad F\ge M_d\bigl(a/(2r)\bigr)^d.
\]
The second inequality follows from
\((1-a)z+a\Sd\subseteq K(z,a)\). Substitution proves
\eqref{eq:uniform}. Monotonicity in \(T\) gives the uniform limit.

\emph{Sharp order.}
Take \(a=1\), \(R=1/2\), and \((2r)^{-1}=m+1/2\) for positive
integers \(m\). Every input after reset is local. By
Lemma~\ref{joint:static}, for all \(T\ge2\),
\[
 \BT-F=\binom{m+d}{d}-\frac{(m+1/2)^d}{d!}
 =\frac{d^2}{2d!}\,m^{d-1}+O_d(m^{d-2}).
\]
For \(d=1\) the difference is exactly \(1/2\). This proves sharpness
over the full parameter range.
\end{proof}

The estimate controls the error relative to \(F\). If \(a/r\) grows
much faster than \(1/R\), this error can exceed the entire coarse
contribution. A separate packing argument retains the integer fine
count and resolves that smaller scale.

\subsection{A finite additive bound for small trigger regions}

\begin{theorem}[Additive packing bound]\label{joint:small}
Suppose
\[
 0<r\le R<\frac12,\qquad r<a,\qquad a+r\le\frac1{2d}.
\]
Set \(q=\ceil{1/(2R)}\), \(n=\ceil{a/r}\), and
\[
 H=\left(\floor{2(a+R+r)(q-1)}+1\right)^d.
\]
Then
\begin{equation}
 \max\{G_R,n^d,G_R+n^d-H\}\le\Bstar\le G_R+n^d,
 \label{joint:sandwich}
\end{equation}
and
\begin{equation}
 0\le G_R+n^d-\Bstar\le H\le(a/R+3)^d.
 \label{joint:remainder}
\end{equation}
\end{theorem}
\begin{proof}
Steer within \(r\) of \(y_i=(2i-1)(a+r)\).  This target is
legal.  The resulting state \(z\) has exterior margins at least
\(a\) and adjacent-coordinate gaps at least \(2a\), so its entire
radius-\(a\) cube belongs to \(\Sd\).  Since \(n\ge2\) and
\(n-1<a/r\), each scalar interval of length \(2a\) contains
\(n\) equally spaced points separated by more than \(2r\).
Their product is a packing of \(n^d\) fine-incompatible inputs.

Independently, form the \(G_R\) ordered tuples from scalar levels
\(0,1/(q-1),\ldots,1\).  They are pairwise more than \(2R\)
apart.  Remove the tuples in the closed box of radius \(a+R+r\)
about \(z\).  Each coordinate interval contains at most
\(\floor{2(a+R+r)(q-1)}+1\) scalar levels. Ignoring the ordering
constraint bounds the number removed by \(H\).  Every remaining
coarse point is more than \(R+r\) from every fine point.  A common
reconstruction with the respective errors \(R\) and \(r\) would
contradict the triangle inequality.  At this one reachable history,
the two packings therefore require at least \(G_R+n^d-H\) outputs.
The separate packing bounds give the maximum in \eqref{joint:sandwich}.

For the upper bound, at any state partition each coordinate interval of
the local radius-\(a\) box into \(n\) equal bins and use their product
midpoints.  Clip each candidate to \([0,1]\) and sort its coordinates.
For an ordered input, clipping and sorting cannot increase the
maximum-coordinate error, so at most \(n^d\) fine candidates suffice.
For completeness, if \(\norminf{v-x}\le e\) and \(x\) is ordered,
the \(i\)-th order statistic of \(v\) lies between \(x_i-e\)
and \(x_i+e\). At least \(i\) entries are at most the latter,
and at least \(d-i+1\) entries are at least the former.  Add the
global dictionary and use it at reset.  This construction is closed
on all legal states.

Finally, \(q-1<1/(2R)\), \(r\le R\), and
\(\floor{u}+1\le u+1\) give \(H\le(a/R+3)^d\).
\end{proof}

The same proof, without the combined coarse packing, gives
\begin{equation}
 \ceil{a/r}^d\le\Bstar\le G_R+\ceil{a/r}^d
 \label{joint:finesandwich}
\end{equation}
whenever \(0<r\le R\), \(r<a\), and \(a+r\le1/(2d)\),
including \(R\ge1/2\).

\begin{corollary}[Simultaneously shrinking global and trigger radii]
\label{joint:shrinking}
If \(R\to0\), \(a\to0\), \(0<r\le R\), and \(r<a\), then
\begin{equation}
 \Bstar=G_R+\ceil{a/r}^d+o(G_R).
 \label{joint:additive}
\end{equation}
The error in \eqref{joint:additive} is nonpositive and is bounded in
magnitude by \(H\) from Theorem~\ref{joint:small}.  Moreover,
\begin{equation}
 \Bstar\sim\frac1{d!(2R)^d}+(a/r)^d.
 \label{joint:shrinkinglead}
\end{equation}
The relative statement \eqref{joint:shrinkinglead} also holds on paths
with \(r\ge a\).
\end{corollary}
\begin{proof}
Eventually Theorem~\ref{joint:small} applies, and
\(H/G_R=O_d((a+R)^d)\to0\), proving \eqref{joint:additive}.
The rounding discrepancy, with \(k=a/r\ge1\), is
\(\ceil{k}^d-k^d=O_d(k^{d-1})\).  Its ratio to \(G_R+k^d\)
is \(O_d(G_R^{-1/d})\), as follows by splitting at
\(k=G_R^{1/d}\).  Apply \eqref{joint:Gasymptotic}.
When \(r\ge a\), use Proposition~\ref{finite:inactive} and
\((a/r)^d\le1=o(G_R)\).
\end{proof}

\subsection{Scale transitions and coding rate}
\label{joint:consequences}

The same leading law has different operational forms depending on whether
the trigger region vanishes.  For a shrinking trigger region the global
and fine costs separate to leading order.  For a trigger region of
positive limiting volume, the shared-volume correction can remain of
leading order.

When \(a,R\to0\), define \(\lambda=aR/r\).  The ratio of the
local to the global term in \eqref{joint:shrinkinglead} is
\(d!(2\lambda)^d\).  Thus \(\lambda\to0\) gives global
dominance, \(\lambda\to\infty\) gives local dominance, and a
finite positive limit retains both terms.  Equal leading contributions
occur at
\begin{equation}
 r\sim 2(d!)^{1/d}aR.
 \label{joint:critical}
\end{equation}
For a nonshrinking trigger, if \(R_n\to0\), \(a_n\to a_0>0\),
and \(r_n/R_n\to\mu\in(0,1]\), the theorem instead gives
\begin{equation}
 (2R_n)^d\Bstar\longrightarrow
 M_d+V_d(a_0)(\mu^{-d}-1).
 \label{joint:nonshrinking}
\end{equation}
If \(r_n/R_n\to0\) in that regime, then
\(\Bstar\sim V_d(a_n)/(2r_n)^d\).

For fixed \(R,a>0\), the bounds above give the stronger estimate
\begin{equation}
 \Bstar(d,R,a,r)=\frac{V_d(a)}{(2r)^d}
       +O_{d,R,a}(r^{1-d}),
 \qquad r\downarrow0.
 \label{joint:fixedradius}
\end{equation}
Define the best local error at integer effective budget \(B\) by
\(r_B^*=\inf\{r>0:\Bstar(d,R,a,r)\le B\}\).
Monotonicity of feasibility in \(r\), together with
\eqref{joint:fixedradius}, gives
\begin{equation}
 r_B^*=\frac{V_d(a)^{1/d}}2 B^{-1/d}
       \bigl(1+O_{d,R,a}(B^{-1/d})\bigr).
 \label{joint:rate}
\end{equation}
Indeed, put \(A=V_d(a)^{1/d}/2\).  Taking \(d\)-th roots in
\eqref{joint:fixedradius} gives
\(\bigl|(\Bstar)^{1/d}-A/r\bigr|\le C\) for all sufficiently
small \(r\), with a fixed constant \(C\).  For large \(B\),
every feasible radius in that range is at least \(A/(B^{1/d}+C)\).
Radii outside that range satisfy the same lower bound automatically.
Conversely,
\(r=A/(B^{1/d}-C)\) is feasible.  These inequalities bound the
infimum without assuming attainment and prove \eqref{joint:rate}.
With \(b\) fixed-length bits and a fixed number \(s\)
of reserved symbols, set \(B=2^b-s\). The leading error is
\(V_d(a)^{1/d}2^{-b/d}/2\).  This expression gives the worst-case
precision at large fixed-length budgets.

\begin{corollary}[A sufficient finite saturation regime]
\label{joint:saturation}
If \(0<r\le R\) and \(a\ge1/2+r\), then
\begin{equation}
 \Bstar(d,R,a,r)=G_r
 =\binom{\ceil{1/(2r)}+d-1}{d}.
 \label{joint:saturationformula}
\end{equation}
\end{corollary}
\begin{proof}
A static radius-\(r\) covering satisfies both requirements.
Conversely, \(r<a\), so steer to a reconstruction within \(r\)
of \((1/2,\ldots,1/2)\).  Every legal next input is then within
\(1/2+r\le a\) of the reconstruction and must satisfy the local
error bound.  Lemma~\ref{joint:static} with radius \(r\) gives
the matching lower bound.
\end{proof}
This sufficient condition leaves the exact onset of saturation open.  The coefficient identity
\(V_d(a)=1/d!\) at \(a\ge1/2\) is a different, asymptotic statement.

\section{Which reconstruction states can be avoided?}
\label{sec:finite}

At high resolution the source can force a near-maximal trigger volume
in a bounded number of transmissions. At a fixed alphabet size, avoiding
even a small set of states can change the exact answer. We first record
when the global cover alone suffices. We then construct a scalar code
with four reachable reconstruction values but only two symbols at each
history. The radii may be real throughout.

\begin{proposition}[No additional cost for the local condition]
\label{finite:inactive}
If $r\ge R$ or $r\ge a$, then
\begin{equation}
 \Bstar(d,R,a,r)=G_R.
 \label{eq:finite:inactive}
\end{equation}
\end{proposition}

\begin{proof}
At reset, the possible reconstructions must give a radius-$R$ cover of
$\Sd$, so every admissible codec has at least $G_R$ symbols.  For the upper
bound, fix a static optimal dictionary $C\subset\Sd$ of that size and use
it at reset.  If $r\ge R$, any globally valid dictionary entry also meets
the local error requirement.  Otherwise it is enough to consider
$a\le r<R$.  All previous reconstructions lie in $C$.  When the trigger
holds, transmit the dictionary index of the previous reconstruction $z$
and retain it. The resulting error is at most $a\le r<R$.  When the
trigger does not hold, use any globally valid entry of $C$.  Every output
remains in $C$, so this rule is valid indefinitely.  The argument includes
both equality boundaries.
\end{proof}

\subsection{A complete two-symbol boundary for large scalar triggers}

When the trigger radius is at least half the interval length, a central
reconstruction makes the whole source domain subject to the fine bound.
For $r<1/4$, two outputs cannot serve such a state.  The question is
whether a globally valid codec can remain near the two ends while
serving every input.  The next theorem gives the exact conditions for
doing so, allowing arbitrary real reconstructions and full histories.

\begin{theorem}[Scalar two-symbol feasibility]
\label{finite:two-symbol}
Suppose
\begin{equation}
 d=1,\qquad a\ge\frac12,\qquad
 0<r<\frac14,\qquad R\ge r.
 \label{eq:finite:two-hypotheses}
\end{equation}
An indefinitely valid codec with at most two symbols exists if and only if
\begin{equation}
 \boxed{R\ge1-3r\quad\text{and}\quad a\le7r-1.}
 \label{eq:finite:two-boundary}
\end{equation}
Whenever it exists, it attains
$\Bstar(1,R,a,r)=2$.
\end{theorem}

\begin{proof}
\emph{Sufficiency.}
Assume \eqref{eq:finite:two-boundary}.  The inequality $a\ge1/2$ then
implies $r\ge3/14>1/6$.  Define four reconstruction states, grouped as
\begin{equation}
 L=\{r,1-3r\},\qquad H=\{3r,1-r\}.
 \label{eq:finite:four-states}
\end{equation}
They satisfy $r<1-3r<3r<1-r$.  At either low state use menu $C_L$, and
at either high state use menu $C_H$, where
\begin{equation}
 C_L=\{r,3r\},
 \qquad
 C_H=\{1-3r,1-r\}
 \label{eq:finite:menus}
\end{equation}
Use $C_L$ at reset.
Both menus cover $[0,1]$ with global radius $R$ because their centers are
separated by $2r\le2R$, and their largest endpoint error is
$1-3r\le R$.

The fine intervals centered at $C_L$ cover $[0,4r]$.  If $z\in L$ and
$|x-z|\le a$, then
\begin{equation}
 x\le z+a\le1-3r+a\le4r.
 \label{eq:finite:low-construction}
\end{equation}
Similarly, the fine intervals centered at $C_H$ cover $[1-4r,1]$, and
for $z\in H$ every local input satisfies
\begin{equation}
 x\ge z-a\ge3r-a\ge1-4r.
 \label{eq:finite:high-construction}
\end{equation}
For a triggered input choose a fine-covering member of its menu. That
same member satisfies the global requirement because $r\le R$.  For any
other input choose a globally covering member.  All selected outputs
belong to $L\cup H$, proving state closure.  Closed intervals ensure that
both equalities in \eqref{eq:finite:two-boundary} are included.

\emph{Necessity.}
Consider any feasible strategy with at most two symbols. No stationarity,
finite-state, or finite-memory restriction is imposed.  Let $K\subset[0,1]$
be the set of actual reconstruction values reached over all finite input
histories and times.  Whenever a value in $K$ is considered below, fix one
complete history reaching it and examine that history's next-output
menu.  Equal numerical reconstructions at different histories need not
have equal menus.

If $a\ge1$, every input is local at every state.  Two intervals of radius
$r<1/4$ cannot cover $[0,1]$, so this case is impossible.  We may therefore
assume $1/2\le a<1$.  The same obstruction applies at any state
$z\in[1-a,a]$, since then every input is within $a$ of $z$.  Consequently
\begin{equation}
 K\subset[0,1-a)\cup(a,1].
 \label{eq:finite:forbidden-center}
\end{equation}
The excluded central interval is closed, as the trigger uses the
non-strict inequality $|x-z|\le a$.

Because $r<a$, steering toward zero and one yields reachable outputs
at most $r$ and at least $1-r$, respectively.  In view of
\eqref{eq:finite:forbidden-center}, both components of $K$ are nonempty.
Define
\begin{equation}
 \ell=\sup\bigl(K\cap[0,1-a)\bigr),\qquad
 h=\inf\bigl(K\cap(a,1]\bigr).
 \label{eq:finite:extrema}
\end{equation}
Neither extremum is assumed to be attained.

Fix a reachable low state $z<1-a$.  Since $z<a$, its local input interval
is exactly $[0,z+a]$, whose length is at least $a\ge1/2>2r$.  A single
fine interval cannot cover it.  Hence the two menu entries are distinct
and both are indispensable for local coverage. Denote them by $u<v$.
Each is an actual reachable output. For either entry, some local input
is not fine-covered by the other, forcing the encoder to select that
entry.  Fine coverage of zero gives $u\le r$.  Since the two fine
intervals cover the connected local interval and both are indispensable,
there can be no gap between them, so $v-u\le2r$.  Thus $v\le3r$ and
\begin{equation}
 z+a\le v+r\le4r.
\end{equation}
Taking the supremum over low reachable states gives
\begin{equation}
 \ell\le4r-a.
 \label{eq:finite:low-sup}
\end{equation}
The same two outputs must also handle input one with global error at
most $R$.  Since their larger member is at most $3r$,
\begin{equation}
 R\ge1-3r.
 \label{eq:finite:global-necessary}
\end{equation}

At a reachable high state $z>a$, the local interval is $[z-a,1]$, again
longer than $2r$.  Its two entries $u<v$ are indispensable and reachable
by the same argument.  Fine coverage of one and the absence of a gap
imply
\begin{equation}
 v\ge1-r,\qquad u\ge v-2r\ge1-3r.
 \label{eq:finite:high-lower}
\end{equation}
Fine coverage of the left endpoint also requires
\begin{equation}
 u\le z-a+r=z-(a-r).
 \label{eq:finite:high-descent}
\end{equation}
By the definition of $h$ and the positivity of $a-r$, choose an actual
high state with $z<h+(a-r)$.  At a complete history reaching that state,
\eqref{eq:finite:high-descent} gives $u<h$.  The value $u$ is reachable.
It cannot be in the high component, whose infimum is $h$, and it cannot
be in the forbidden central interval.  It must therefore be low.  Using
\eqref{eq:finite:high-lower},
\begin{equation}
 \ell\ge u\ge1-3r.
 \label{eq:finite:low-lower}
\end{equation}
Combining \eqref{eq:finite:low-sup} and \eqref{eq:finite:low-lower}
gives $a\le7r-1$. Equation~\eqref{eq:finite:global-necessary} supplies the other
condition in \eqref{eq:finite:two-boundary}.  The argument uses neither
closedness nor finiteness of $K$.

Finally, Proposition~\ref{finite:one-symbol} excludes one symbol under
\eqref{eq:finite:two-hypotheses}, because $r<a$ and $r<1/2$.  Thus every
feasible two-symbol construction in this range is optimal.
\end{proof}

The two inequalities have different origins.  The global radius must
allow the same two outputs that cover a local interval to serve the
opposite endpoint.  The trigger-radius inequality also enforces
continuation. Some reachable high state must lead to a reachable low state
whose own local interval is coverable.  The converse establishes both
constraints at actual reachable histories, without assuming that the
state set is finite or that its extrema are attained.

\begin{corollary}[Two-versus-three-symbol phase diagram]
\label{finite:phase}
For $d=1$, $a\ge1/2$, $1/6\le r<1/4$, and $R\ge r$,
\begin{equation}
 \Bstar(1,R,a,r)=
 \begin{cases}
  2,& R\ge1-3r\ \text{and}\ a\le7r-1,\\
  3,& \text{otherwise}.
 \end{cases}
 \label{eq:finite:phase}
\end{equation}
\end{corollary}

\begin{proof}
Theorem~\ref{finite:two-symbol} decides two-symbol feasibility, and
Proposition~\ref{finite:one-symbol} rules out one symbol.  The static
dictionary $\{1/6,1/2,5/6\}$ has error at most $1/6\le r\le R$, so
three symbols always suffice.
\end{proof}

\begin{figure}[tb]
\centering
\begin{tikzpicture}[x=9cm,y=4.5cm,font=\small]
 \fill[blue!5] (0,0) rectangle (1,1);
 \fill[green!22!blue!12] (0.666666667,0) -- (1,0) --
   (1,0.5) -- (0.666666667,0.111111111) -- cycle;
 \draw[thick] (0,0) -- (1,0);
 \draw[thick] (0,0) -- (0,1) -- (1,1);
 \draw[dashed] (1,0) -- (1,1);
 \draw[thick,green!35!black] (0.666666667,0) --
   (0.666666667,0.111111111) -- (1,0.5);
 \foreach \x/\lab in {0/{1/6},0.4/{1/5},0.666666667/{2/9},1/{1/4}} {
   \draw (\x,0) -- (\x,-0.025);
   \node[below] at (\x,-0.025) {$\lab$};
 }
 \foreach \y/\lab in {0/{1/2},0.5/{3/4},1/{1}} {
   \draw (0,\y) -- (-0.012,\y);
   \node[left] at (-0.012,\y) {$\lab$};
 }
 \node at (0.45,0.66) {\large $B^\star=3$};
 \node at (0.86,0.13) {\large $B^\star=2$};
 \node[above,rotate=30] at (0.84,0.32) {$a=7r-1$};
 \node[below] at (0.5,-0.12) {Local tolerance $r$};
 \node[rotate=90] at (-0.12,0.5) {Trigger radius $a$};
\end{tikzpicture}
\caption{Exact scalar phase diagram at \(R=1/3\), on
\(1/6\le r<1/4\) and \(1/2\le a\le1\).
The shaded two-symbol region satisfies \(r\ge2/9\) and \(a\le7r-1\);
its solid boundary is included. The dashed right edge \(r=1/4\) is
excluded from this plot's parameter region. At that separate endpoint,
two static symbols suffice for every displayed \(a\).}
\label{fig:scalar-phase}
\end{figure}
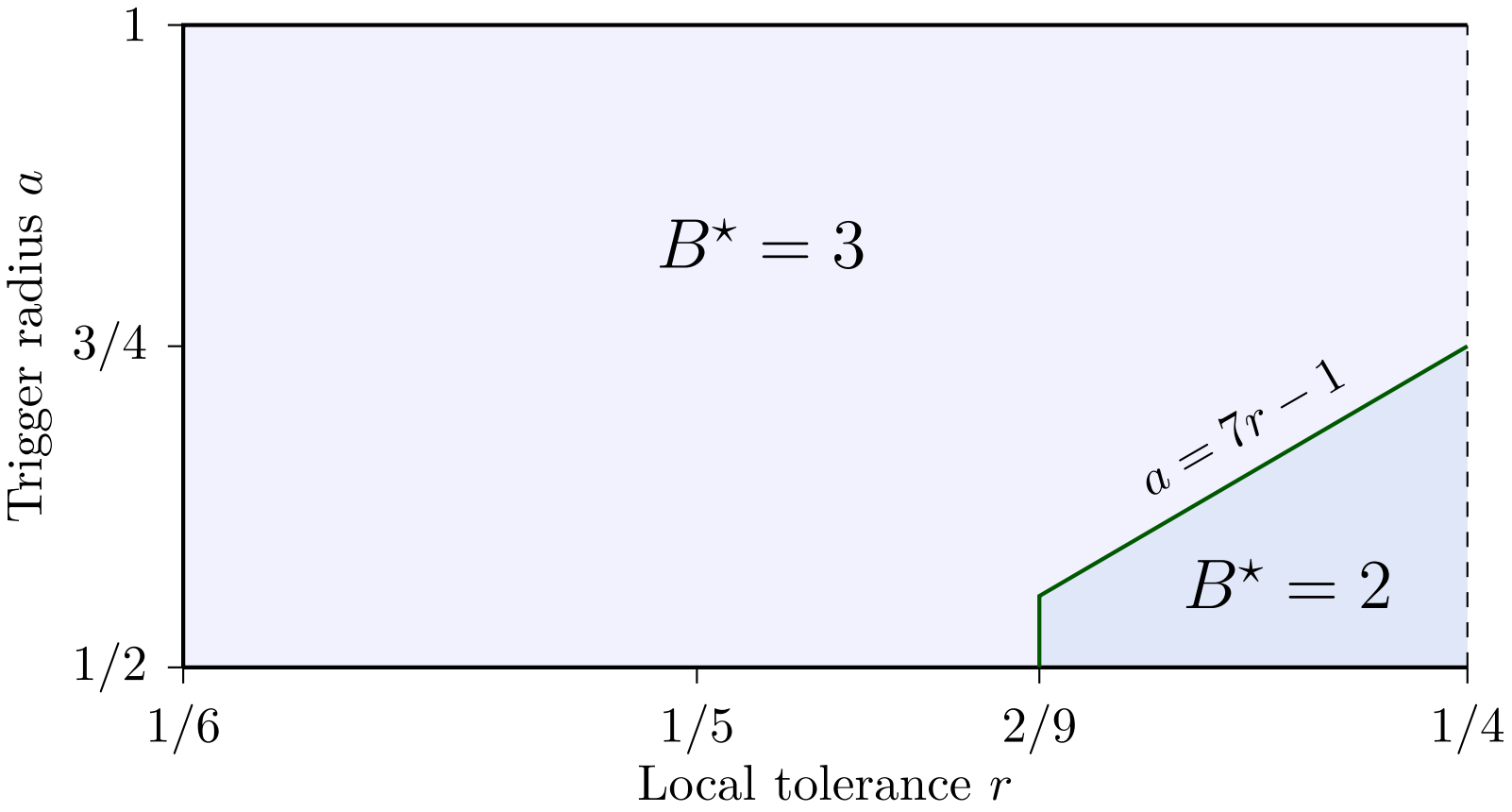

The two-symbol region in \eqref{eq:finite:phase} is nonempty only for
$r\ge3/14$.  At $r=3/14$, it requires $a=1/2$ and $R\ge5/14$.
These thresholds follow directly from $a\ge1/2$ and $a\le7r-1$.
They concern indefinite operation.

The phase formula excludes the endpoint $r=1/4$
(Figure~\ref{fig:scalar-phase}).
With $a\ge1/2$ and $R\ge r$, the exact answer for $1/4\le r<1/2$ is
two, using the static dictionary $\{1/4,3/4\}$. For $r\ge1/2$ it is one.
For $r<1/6$, Theorem~\ref{finite:two-symbol} remains an exact feasibility
criterion for two symbols but does not determine every larger optimum.

\subsection{Why the reachable state set matters}

Take the real parameter tuple
\begin{equation}
 (R,a,r)=\left(\frac13,\frac59,\frac29\right).
 \label{eq:finite:example}
\end{equation}
The boundary conditions in Theorem~\ref{finite:two-symbol} hold with
equality, so $\Bstar=2$.  The attaining policy uses the states
\begin{equation}
 L=\left\{\frac29,\frac13\right\},\qquad
 H=\left\{\frac23,\frac79\right\},
\end{equation}
and the menus $\{2/9,2/3\}$ and $\{1/3,7/9\}$, respectively.
In contrast, if the previous reconstruction were $z=4/9$ or $z=5/9$,
the whole unit interval would trigger the fine requirement.  At either
center, two fine intervals have total length at most $4r=8/9<1$, while
three fine-covering outputs suffice.  Thus the one-step optimum at either
of these otherwise legal centers is three.

If $m(z)$ denotes the minimum number of outputs needed for one-step
coverage at a specified center $z$, with no restriction on which states
can subsequently be reached, then this example gives
\begin{equation}
 \Bstar(1,1/3,5/9,2/9)=2
 \;<\;\max_{z\in[0,1]}m(z)=3.
 \label{eq:finite:state-avoidance}
\end{equation}
The optimal codec achieves the smaller budget by keeping its
reconstructions outside the difficult central interval.  For this
rational example, scaling by nine puts its four states and both menus
on the integer grid of Section~\ref{exact:section}. They form a closed
set passing the reset test at budget two.  The two difficult central
states fail their very first two-symbol menu test and are discarded.
Consequently,
taking the worst one-step covering number over every legal center does
not in general solve the finite causal problem.  We have no general formula for small triggers $a<1/2$ with $r<a$, and large triggers with
$r<1/6$ requiring larger alphabets.

\section{Algorithms and verifiable finite optima}
\label{sec:computation}

\subsection{Scalar complexity and a structured multidimensional solver}
\label{exact:algorithms}

The finite characterization reduces synthesis to repeated menu-cover
tests.  In one dimension the allowed outputs form intervals.
In higher dimensions the solver branches over candidate outputs.

For $d=1$, every probe at a fixed state allows an interval of integer
outputs.  Given a retained set $K$, order these intervals by increasing
right endpoint.  When an interval is not yet hit, select the largest
available point of $K$ not exceeding its right endpoint. Declare failure
if that point is below its left endpoint.  This is an exact greedy
interval-piercing algorithm.  To justify the exchange step, replace the
point of an optimal completion containing all previously selected greedy
points and hitting the first unhit interval by the greedy
point.  The replacement moves right but does not pass that interval's
right endpoint.  Every later interval has an endpoint at least as far
right, so any later interval hit by the replaced point remains hit.

An $O(N)$ predecessor table supports the greedy selections for arbitrary
$K$.  Precomputing the interval lists and their endpoint order for all
states takes $O(N^2)$ storage. Integer endpoints permit linear-time
ordering for each list.  A round of all state tests takes $O(N^2)$
arithmetic operations, and there are at most $N+1$ strict deletion
rounds.  Fixed-budget feasibility therefore takes $O(N^3)$ arithmetic
operations after preprocessing, and binary search for the optimum takes
$O(N^3\log N)$, with $O(N^2)$ basic working memory.  These bounds are
\emph{pseudopolynomial} because clearing denominators may make $N$ large
relative to the input bit length.
After radii are capped at the domain diameter, the arithmetic counts
use a unit-cost model for integers of size $O(\log N)$ bits.
The $O(N^2)$ storage bound refers to the interval
lists, predecessor data, and current menus. It does not bound the size
of a separately retained execution log or certificate archive.

For general $d$, the implementation stores candidate-output sets as
integer bitsets.  Global constraints are shared across states. Fine
constraints are added only for triggered probes.  If one constraint set
is contained in another, only the smaller set is needed.  This reduction
remains valid after intersection with any current retained set.  Within
each menu-cover test, duplicate or dominated output columns are also
removed, using only currently retained candidate outputs.  This local
reduction does not delete a reconstruction state from the game merely
because another output covers more of that test's probes.  The reflection
\[
 T(v)_i=N-v_{d+1-i}
\]
preserves the domain, probes, distances, and error conditions, and allows
paired processing of reflected states.  Menus that survive a state
deletion are reused. Reverse dependencies identify only the menus that
must be solved again.

The underlying deletion logic remains exact.  Every genuinely feasible
closed set is contained in the current retained set.  A state with no
$B$-entry cover in that larger set cannot belong to a feasible closed
subset.  Thus asynchronous deletions preserve all winning states.
When no invalid menu remains, the saved menus provide a closed strategy.
If the reset cover fails, no winning subset can satisfy reset.  Budget
monotonicity permits binary search between static global and fine-cover
bounds.

These reductions improve the implementation without proving a polynomial
bound for general dimension.  The cardinalities in
\eqref{exact:counts}, the cover search, and its proof graph can all grow
rapidly.  Conversely, generic hardness of set cover or safety-game
optimization alone does not establish hardness for this geometric
subclass.

\subsection{Certified finite optima}
\label{exact:results}

The implementation produces a closed policy at a feasible budget and an
infeasibility certificate at the next smaller budget.  The latter is a
directed acyclic proof graph.  Its leaves use empty candidate sets,
exhausted budget, coverage-capacity inequalities, or pairwise
incompatible constraints. Internal nodes branch exhaustively over all
outputs that can satisfy a selected unmet constraint.  The certificate
records the state-deletion order and the final failed reset cover.

A separate checker recomputes the integer geometry and verifies all
constraint and output-column reductions, every proof branch, the
deletion order, and policy closure.  It neither imports the solver nor
reruns the optimization.  All decisions use exact integer comparisons.
The solver uses NumPy only to accelerate integer distance tables.  The
implementation rejects parameter sizes that could overflow those
tables.  This implementation restriction does not alter the mathematical
finite-reduction theorem.

Table~\ref{exact:table} fixes the radii and varies the dimension.
The number of probes grows from 91 to 18,564 while the optimal alphabet
grows from four symbols to eighteen.

\begin{table}[tb]
\centering
\caption{Certified optima for $(R,a,r)=(1/2,1/3,1/6)$. Each row
has a feasible policy at \(\Bstar\) and a certificate excluding
\(\Bstar-1\).}
\label{exact:table}
\begin{tabular}{rrrr}
\toprule
$d$ & States $|V|$ & Probes $|P|$ & $\Bstar$\\
\midrule
2 & 28  & 91     & 4 \\
3 & 84  & 455    & 7 \\
4 & 210 & 1820   & 10 \\
5 & 462 & 6188   & 14 \\
6 & 924 & 18564  & 18 \\
\bottomrule
\end{tabular}
\end{table}

For \(d=6\), the policy retains 915 of the 924 states.
The checker examines 17,004,624 state--input pairs and 4,111
nodes of the infeasibility proof. Only the retained set must remain
closed at budget 18. The search for \(d=7\) did not finish within
the allotted time, so no optimum is reported for it.

\subsection{Checks on the horizon formulas}
\label{exact:formal-scope}

An independent interval recursion tested Proposition~\ref{finite:one-symbol}
on 117,800 scaled scalar tuples with \(1\le N\le30\),
\(1\le\eta\le\rho\le N\), and \(0\le\alpha\le N\).
It agreed on the first failure or indefinite feasibility in every
case. The delayed transitions in Corollary~\ref{exact:delay} were
also checked for \(1\le L\le64\).

For ten three-dimensional grids, the extrema in \eqref{eq:h} were
restricted to grid points, with the continuous trigger volumes evaluated
exactly. Each grid gave \(H_T/a^3=1/2,4,7,8,8\) for \(T=2,\ldots,6\)
in this restricted calculation. A further 4,279 lattice cases
in dimensions one through four compared the direct condition in
\eqref{eq:quantifiers} with Proposition~\ref{prop:graph} and
Corollary~\ref{cor:closed}. All agreed. The checks count equivalent
scalings separately. They test the formulas on finite sets.
The continuous claims follow from the preceding proofs and
Appendix~\ref{app:threshold}.

\section{Conclusion}
\label{sec:discussion}

A test of \(2d+1\) transmissions determines the leading alphabet cost
in dimension \(d\). The worst reset input and the best admissible reset
output determine how much of that cost is already visible at a shorter
horizon. The cutoff is sharp because a reset near a corner can delay
access to a full trigger cube. For the exact integer cost, even a
one-symbol code can fail for the first time arbitrarily late.

Two questions remain open. The uniform bound is sharp over all radii,
but it does not identify the second-order term for a given nonsaturated
trigger region. Such a term could distinguish horizons with equal leading
cost. Also, the exact finite recursion grows rapidly with dimension.
A smaller representation of the retained reconstruction set could make
larger instances tractable. The present estimates hold at fixed dimension.

\appendices
\section{The first horizon with full leading cost}
\label{app:threshold}

Theorem~\ref{th:horizon} bounds the horizon uniformly. Here we determine
when a particular horizon suffices. Let \(n=T-2\), \(b=na\), and
\(\mathcal P=\{y\in\Sd:v(y)=V_d(a)\}\). Attainment of all extrema in
\eqref{eq:h} gives
\begin{equation}\label{eq:quantifiers}
 H_T=V_d(a)
 \ \Longleftrightarrow\
 \exists x\in\Sd\quad\forall z\in K(x,R)\quad
 \exists y\in\mathcal P\ \text{with }\norminf{y-z}\le b .
\end{equation}
Thus the first sufficient horizon is two plus the least nonnegative
integer \(n\) passing the appropriate test below. The test is monotone
in \(n\), and \(2d-1\) always passes.

\subsection{Trigger cubes that fit in the ordered domain}

\begin{proposition}\label{prop:graph}
Let \(0<a\le1/(2d)\). Use indices \(0,\ldots,d+1\) and set
\[
 p_0=0,\quad p_i=(2i-1)a\ (1\le i\le d),\quad
 p_{d+1}=2da,\qquad e_i=\mathbf 1_{\{1\le i\le d\}} .
\]
For each \(i<j\), put \(\Delta=p_j-p_i\), \(s=e_i+e_j\), and
assign the edge from \(i\) to \(j\) length
\begin{equation}\label{eq:edges}
 \ell_{ij}=
 \begin{cases}
 0,&\Delta\le bs,\\
 \Delta+(R-b)s,&\Delta>bs.
 \end{cases}
\end{equation}
Then \(H_T=V_d(a)\) if and only if the longest path from \(0\)
to \(d+1\) has length at most one.
\end{proposition}
\begin{proof}
A full trigger cube fits precisely when \(y_1\ge a\),
\(y_d\le1-a\), and neighboring coordinates differ by at least \(2a\).
Any strict violation loses positive volume. Append endpoints zero and
one to \(x,z,y\). Thus \(y\in\mathcal P\) exactly when \(y_i-p_i\)
is nondecreasing, including the endpoints. For fixed \(z\), these
differences must be selected from the intervals
\[
 [\,z_i-p_i-be_i,\ z_i-p_i+be_i\,].
\]
Such a selection exists if and only if every earlier lower endpoint
is at most every later upper endpoint. Running maxima of the lower
endpoints give a selection. Equivalently,
\(z_j-z_i\ge\Delta-bs\) for each pair \(i<j\).

For any reset input \(x\), the least possible difference over all
\(z\in K(x,R)\) is
\[
 \min_z(z_j-z_i)=\max\{0,x_j-x_i-Rs\}.
\]
Indeed, the coordinate intervals have ordered lower and upper endpoints.
Project a common scalar onto all of them. For the given pair choose
that scalar in their intersection if possible, and between the intervals
otherwise. This attains the bound and respects the fixed endpoints.
The minimizing \(z\) may depend on the pair because the inequality
must hold for every \(z\).

Consequently \eqref{eq:quantifiers} requires exactly
\(x_j-x_i\ge\ell_{ij}\) for all \(i<j\), with \(x_0=0\),
\(x_{d+1}=1\). Summing along paths gives necessity.
For sufficiency set each interior \(x_i\) to the longest distance
from zero. The edge lengths are nonnegative, so the coordinates are
ordered. The last endpoint may be raised to one.
\end{proof}

\begin{corollary}[Explicit test]\label{cor:closed}
Write \(\lambda=R-na\) and \(h=\ceil{n/2}\).
If \(\lambda\le0\) the longest distance is \(2da\).
Otherwise it is the maximum of \(2da\) and at most three quantities
\begin{equation}\label{eq:closed}
 (2d-2+m)a+(2k_m+m)\lambda,\qquad
 k_m=\floor{\frac{d-1-mh}{n+1}},
\end{equation}
where \(m\in\{0,1,2\}\) and \(mh\le d-1\).
\end{corollary}
\begin{proof}
The direct edge has length \(2da\). When \(\lambda\le0\), each
length is at most its \(p\)-increment. Otherwise consider paths using
at least one interior vertex. Call a positive edge active. Suppose
\(m\) of the two boundary edges and \(k\) interior edges are active.
Each active boundary edge uses at least \(h\) index steps beyond the
nearest interior endpoint. An active interior edge uses at least \(n+1\)
steps. Hence \(mh+k(n+1)\le d-1\). Each inactive boundary edge
loses at least \(a\) of the total \(p\)-increment. This gives the
upper bound in \eqref{eq:closed}.

For \(n=0\) the path through all vertices attains the largest candidate
at \(m=2\). For \(n>0\), choose the first interior index as \(1+h\)
if its boundary edge is active and \(1\) otherwise. Choose the last as
\(d-h\) or \(d\) by the same rule. If \(k_m>0\), divide this span
into \(k_m\) jumps of length at least \(n+1\), adding any surplus to
the last jump. If \(k_m=0\) and \(m>0\), use one interior vertex
and assign all surplus to an active boundary edge. The case
\(k_m=m=0\) is dominated by the direct edge.
\end{proof}

\subsection{Intermediate and large trigger radii}

\begin{proposition}\label{prop:intermediate}
For \(1/(2d)<a<1/2\) there is a unique maximizer \(y^*\).
It satisfies \(y_1^*=a\), \(y_d^*=1-a\) and
\(y_i^*+y_{d+1-i}^*=1\). With
\(m_*=\max_i\min\{y_i^*,1-y_i^*\}\),
\begin{equation}\label{eq:mid}
 H_T=V_d(a)\quad\Longleftrightarrow\quad
 b\ge\min\{R,\max\{m_*,R-a\}\}.
\end{equation}
For odd \(d\), \(m_*=1/2\).
For \(1/2\le a\le1\), the first sufficient horizon is two if
\(a=1\) or \(R\le a-1/2\), and three otherwise.
\end{proposition}
\begin{proof}
First consider intermediate \(a\). Clipping a center into
\([a,1-a]^d\) enlarges its trigger region strictly if any coordinate
changes. Indeed the projected intervals can only expand, and at least
one expands strictly. Both bodies are full dimensional, so strict
inclusion gives a strict volume increase.

For an unclipped center \(y\), change variables to
\(u_i=(x_i-y_i+a)/(2a)\). The normalized body is
\[
 Q(t)=\{u\in[0,1]^d:u_i-u_{i+1}\le t_i,\ 1\le i<d\},\qquad
 t_i=(y_{i+1}-y_i)/(2a).
\]
All nonnegative gaps with \(\sum_i t_i\le 1/(2a)-1<d-1\) are
feasible. An increase in any gap below one, up to one, strictly
increases volume. A point with only its \(i\)th coordinate positive
witnesses strict inclusion, and the bodies have interior.
Gaps above one are redundant. Thus at a maximum every gap is at most
one and the sum constraint is tight. This fixes both endpoint centers.

If \(t,s\) maximize volume, the Minkowski average of \(Q(t),Q(s)\)
lies in \(Q((t+s)/2)\). Equality must hold in the Brunn--Minkowski
inequality \cite{G02}. Equal volumes imply that the two convex bodies
are translates. All their coordinate projections equal \([0,1]\),
so the translation vanishes. Each gap is recovered as the maximum of
\(u_i-u_{i+1}\) on the body. Thus both gap vectors, and hence both
centers, coincide. Reflection and reversal give the symmetry.

For \(b\ge R\) choose \(x=y^*\). For \(b<R\), every coordinate
projection of \(K(x,R)\) must fit in the radius-\(b\) interval
about \(y_i^*\). Such a projection must touch zero or one, since an
unclipped interval has length \(2R>2b\). This requires \(b\ge m_*\).
The first upper endpoint is at least \(R\), giving \(b\ge R-a\).
Conversely, round each \(y_i^*\) to zero or one at \(1/2\).
The resulting ordered \(x\) has projections \([0,R]\) or \([1-R,1]\).
Both bounds together ensure the required containment.

Finally, for \(a\ge1/2\), \(\mathcal P=\Sd\cap[1-a,a]^d\).
At \(T=2\), the whole reset neighborhood must fit in this set.
If \(a<1\), this requires \(2R\le2a-1\) and is attained by the
midpoint. If \(a=1\) every center works. At \(T=3\) every center is
within \(a\) of the midpoint.
\end{proof}
For even \(d\) in the intermediate range, \eqref{eq:mid} still
requires the maximizing center. Appendix~\ref{joint:coefficient}
gives the lower-dimensional optimization for finding it.

\section{Evaluating the geometric coefficient}
\label{joint:coefficient}

Two coefficient regimes follow directly from fitting a cube or covering
the whole domain.
\begin{equation}
 V_d(a)=
 \begin{cases}
 (2a)^d,&0\le a\le1/(2d),\\
 1/d!,&a\ge1/2.
 \end{cases}
 \label{joint:easyvolume}
\end{equation}
In the first case use centers \(z_i=(2i-1)a\). In the second use
the constant center \((1/2,\ldots,1/2)\).
These cases give \(V_1(a)=\min\{2a,1\}\) for all normalized
scalar trigger radii.

For intermediate radii, the Brunn--Minkowski inequality implies that
\(z\mapsto\vol_dK(z,a)^{1/d}\) is concave. For \(0\le t\le1\),
\[
 tK(z,a)+(1-t)K(y,a)\subseteq K(tz+(1-t)y,a).
\]
Thus computing \(V_d(a)^{1/d}\) is a concave maximization over a
convex domain.  Reflection and reversal preserve the objective, so
averaging a maximizer with its reflected center gives a symmetric
maximizer.  The concavity used here follows directly from classical
Brunn--Minkowski theory \cite{G02}.

For \(0<a\le1/2\) and \(d\ge2\), clipping each center coordinate
to \([a,1-a]\) enlarges its in-domain interval and preserves order.
Then moving the first center to \(a\) cannot decrease the volume.
Translate the first input coordinate downward by the same amount.
Likewise move the last center to \(1-a\).  Writing
\(t_i=(z_{i+1}-z_i)/(2a)\) gives
\begin{equation}
 \frac{V_d(a)}{(2a)^d}
 =\max_{\substack{t_i\ge0\\ \sum_{i=1}^{d-1}t_i=1/(2a)-1}}
 P_d(t),\qquad
 P_d(t)=\vol_d\{u\in[0,1]^d:u_i-u_{i+1}\le t_i\}.
 \label{joint:gapopt}
\end{equation}
The evaluation of \(P_d\) is a classical ordered-rectangle problem.
In a run-recurrence form of Steck's determinant
\cite{P72}, put \(P_0=P_1=1\) and, for \(n\ge2\),
\begin{equation}
 P_n=P_{n-1}+
 \sum_{\ell=1}^{n-1}(-1)^\ell
 \frac{\bigl(1-\sum_{j=n-\ell}^{n-1}t_j\bigr)_+^{\ell+1}}
      {(\ell+1)!}\,P_{n-\ell-1}.
 \label{joint:steck}
\end{equation}
Each \(P_j\) uses the first \(j-1\) gaps.  One can also derive
\eqref{joint:steck} by inclusion--exclusion. A consecutive run of
\(\ell\) violated neighboring inequalities has the simplex volume
shown in the summand. Disjoint runs use disjoint coordinates.
Classify selected edge sets by the final run to obtain the recurrence.
For a specified gap vector, it takes \(O(d^2)\) arithmetic operations
after forming gap prefix sums.  This evaluation does not by itself
solve the outer maximization over centers.  The recurrence computes
the classical ordered-rectangle volume. The causal bounds identify
how its maximum determines the operational alphabet budget.

For example, symmetry and the endpoint reduction give, for
\(0<a\le1/2\),
\begin{align}
 V_2(a)&=4a^2-\frac{(4a-1)_+^2}{2},\label{joint:V2}\\
 V_3(a)&=8a^3-2a(3a-1/2)_+^2+\frac{(4a-1)_+^3}{6}.
 \label{joint:V3}
\end{align}
These coefficients apply to arbitrary fixed positive global tolerance
in \eqref{joint:fixedradius}. They do not require integer refinement
or equality of the global and trigger radii.

For instance, \(V_3(1/4)=3/32\). With \(R=a=1/4\) and
\(r=1/(4k)\), Theorems~\ref{th:horizon} and~\ref{joint:main}
give \(\BT=3k^3/4+O(k^2)\) uniformly for \(T\ge3\) as
\(k\to\infty\). The second-order coefficient and any single-symbol
differences between horizons are outside this estimate.

\begingroup
\raggedright

\endgroup

\end{document}